\documentclass[10pt,lettersize,journal,comsoc]{IEEEtran}

\usepackage{amsmath,amssymb,amsfonts}
\usepackage[linesnumbered,ruled,vlined]{algorithm2e}
\usepackage{array}
\usepackage[caption=false,font=normalsize,labelfont=sf,textfont=sf]{subfig}
\usepackage{textcomp}
\usepackage{stfloats}
\usepackage{url}
\usepackage{graphicx}
\usepackage{cite}
\usepackage{placeins}
\usepackage[hidelinks]{hyperref}

\newtheorem{lemma}{Lemma}

\begin{document}

\title{Knapsack-DRL-Based Robust Resource Allocation for Wireless Networked Control Systems under Imperfect CSI}

\author{Elif Beray Sariisik,~\IEEEmembership{Graduate Student Member,~IEEE} and Sinem Coleri,~\IEEEmembership{Fellow,~IEEE}

\thanks{The authors are with the Department of Electrical and Electronics Engineering, Koç University, 34450 Istanbul, Türkiye (e-mail: esariisik25@ku.edu.tr; scoleri@ku.edu.tr). Elif Beray Sariisik is supported by AI Fellowship provided by the KUIS AI Research Center.}}

\maketitle

\begin{abstract}
Wireless networked control systems (WNCSs) require reliable and timely sensor updates under stringent power and schedulability constraints. However, resource-allocation methods assuming perfect channel state information (CSI) may violate system constraints with CSI estimation errors. We propose a robust resource-allocation framework that combines robust optimization with knapsack-based deep reinforcement learning (DRL) to minimize total power consumption while satisfying peak age-of-information (PAoI) reliability, transmit-power, and schedulability constraints under imperfect CSI. The CSI estimation error is modeled as a complex Gaussian random variable whose unknown variance is estimated from channel observations. The resulting PAoI chance constraint is transformed into a deterministic robust constraint using Bernstein’s inequality. The derived optimality conditions reduce the joint optimization of sampling periods, transmit powers, and blocklengths to a discrete blocklength-selection problem. This problem is formulated as a multiple-choice knapsack problem where each sensor selects one feasible blocklength under a global schedulability budget. The proposed Knapsack-DRL algorithm sequentially selects blocklengths through a teacher-guided mechanism that verifies robust PAoI and scheduling feasibility, accounts for the remaining schedulability budget, and preserves sufficient budget for subsequent sensors. Simulations demonstrate that the proposed framework achieves higher power efficiency and more reliable constraint satisfaction than representative robust and non-robust learning-based and rule-based resource-allocation methods.
\end{abstract}


\section{Introduction}

\IEEEPARstart{W}{ith} the increasing deployment of wireless networked control systems (WNCSs) in mission-critical applications, the reliable and timely delivery of sensor measurements has become crucial \cite{ColeriWNDSurvey}. WNCSs are widely used in application domains such as industrial automation \cite{Ding2013IndustrialWNCS}, avionics \cite{Zeng2016UAVCommunications}, automotive control \cite{Bai2012AutomotiveApplications}, and healthcare monitoring \cite{Prakash2016Health}. Nonetheless, their operation is challenged by practical wireless impairments, including transmission failures, limited power budgets, channel uncertainty, and communication delays. The timeliness and reliability of WNCSs are commonly characterized using metrics such as age of information (AoI) \cite{Yates2021AoISurvey}, peak age of information (PAoI) \cite{Zhang2021URLLCPAoI,Xu2023UAVPAoI}, maximum allowable packet delay (MAD), and stochastic maximum allowable transfer interval (MATI) \cite{Sadi2017EnergyControlWNCS,Ali2024OTDRLURLLCWNCS,Sadi2014MinimumEnergy}. These metrics quantify the freshness of the information available at the controller, packet-delivery latency, and the time between consecutive state updates successfully delivered to the controller. Meeting the corresponding reliability and timeliness requirements generally depends on accurate channel state information (CSI). However, the perfect-CSI assumption commonly adopted in WNCS studies overlooks practical CSI estimation, prediction, and feedback errors \cite{Wang2025RSMAWNCS,Yu2020IRSGreenComm}.

\subsection{Related Work}

CSI uncertainty has been addressed through both model-based robust resource-allocation and transmission-design methods \cite{Yu2020IRSGreenComm,Vaezy2025CSIRJ,Li2022RobustWPTDMIMO,Mashdour2024CellFreeRobust,Chen2022RISVehicular,Omid2024IRSRobustNOMA}, and machine learning-based approaches that enable adaptive decision-making under uncertain, partial, or delayed CSI \cite{Kim2021MultiIRSDRL,Omid2025RLDelayedCSI,Zhang2024RiskSensitiveDRL,Shi2023DRLImperfectCSI,Peng2021ChanceConstrainedRL}. Model-based methods characterize CSI uncertainty using predefined uncertainty sets or probability distributions and solve the resulting worst-case or probabilistic optimization problems using analytical techniques. \cite{Yu2020IRSGreenComm} studies robust resource allocation under deterministic norm-bounded CSI uncertainty, where worst-case signal-to-interference-plus-noise ratio (SINR) constraints are reformulated as linear matrix inequalities (LMIs) through the S-procedure and solved using semidefinite programming. Ellipsoid-bounded CSI uncertainty is considered in \cite{Vaezy2025CSIRJ},  where the resulting max–min optimization problem is addressed through iterative convex subproblems involving LMI constraints. In \cite{Li2022RobustWPTDMIMO}, Gaussian and distributionally robust CSI uncertainty models are adopted, and the resulting chance constraints are approximated using Bernstein inequalities. \cite{Mashdour2024CellFreeRobust} considers a norm-bounded CSI error model and solves the corresponding worst-case formulation using a gradient-based method that minimizes the expected mean-square error. In \cite{Chen2022RISVehicular}, CSI uncertainty is captured through a statistical channel model without instantaneous CSI, leading to a stochastic robust optimization formulation with probabilistic constraints, solved using alternating optimization and quadratic surrogate approximations. \cite{Omid2024IRSRobustNOMA} models the uncertainty in both direct and reflected channels using norm-bounded error sets. The resulting worst-case quality-of-service (QoS) constraints are transformed into LMIs using the S-procedure and incorporated into a penalty dual-decomposition framework. Despite their analytical tractability, model-based approaches rely on predefined uncertainty models and may therefore produce conservative solutions while offering limited adaptability to dynamically changing wireless environments.

Machine learning-based frameworks, on the other hand, can learn resource-allocation policies directly from data and adapt to time-varying channel conditions. In \cite{Kim2021MultiIRSDRL}, CSI uncertainty is represented through partial and time-varying observations of the effective channel powers, and joint power control and beamforming are formulated as a multi-agent deep reinforcement learning (DRL) problem. \cite{Omid2025RLDelayedCSI} considers delayed CSI feedback, where the gateway makes decisions based on outdated CSI snapshots, and formulates precoder selection as a sequential decision-making problem solved using deep Q-learning. In \cite{Shi2023DRLImperfectCSI}, CSI uncertainty is modeled using an additive Gaussian estimation error with known variance. The resulting probabilistic spectral efficiency maximization problem is converted into a deterministic formulation and addressed using a dual-module DRL framework. Although these studies enable learning-based resource allocation under uncertain, partial, or delayed CSI, they mainly focus on improving communication performance and do not explicitly ensure the satisfaction of stringent system constraints during training and deployment.

Safe DRL techniques have been developed to enforce constraint satisfaction throughout both learning and execution. In \cite{Peng2021ChanceConstrainedRL}, a chance-constrained learning framework is proposed for vehicular control systems, where uncertainty is represented by stochastic disturbances with known distributions and safety is enforced through an actor-critic framework. In \cite{Berire2025SafeDRLPAoI}, a multi-agent double dueling deep Q-network (D3QN) framework is developed for WNCSs under ultra-reliable low-latency communication requirements. A teacher-student mechanism projects infeasible actions onto the feasible set to guarantee satisfaction of the PAoI violation constraints during learning. Nevertheless, these approaches do not explicitly incorporate CSI uncertainty into their safety mechanisms. Consequently, they cannot guarantee robust constraint satisfaction when WNCS resource-allocation decisions are made using imperfect CSI.

\subsection{Main Contributions}

In this paper, we propose a robust resource allocation framework for WNCSs operating under imperfect CSI by integrating robust optimization theory with knapsack-based DRL. The objective is to minimize the total power consumption while satisfying PAoI reliability, per-sensor transmit-power, and system-level schedulability constraints. The proposed framework combines model-based uncertainty handling with learning-based sequential resource allocation: CSI estimation errors are incorporated into a robust PAoI feasibility condition, while the resulting discrete resource-allocation problem is represented as a multiple-choice knapsack problem and solved through a teacher-guided DRL algorithm. This integration enables the learning agent to adapt its allocation policy while preserving robust feasibility under channel uncertainty. 

The main contributions of this paper are summarized as follows:
\begin{itemize}

\item We propose a novel robust resource allocation framework for WNCSs operating under imperfect CSI that unifies model-based robust constraint reformulation and learning-based sequential decision-making, for the first time in the literature. 

\item We derive a deterministic robust reformulation of the probabilistic PAoI reliability constraint under imperfect CSI using the Bernstein inequality. Specifically, the CSI estimation error is incorporated into a lower bound on the effective channel power, through which the PAoI chance constraint is conservatively converted into a deterministic transmit-power feasibility condition.

\item We develop a Knapsack-DRL algorithm for sequential blocklength allocation under imperfect CSI, for the first time in the literature, by reducing the original problem to a multiple-choice knapsack problem under a global schedulability budget. A teacher-based mechanism verifies robust PAoI and scheduling feasibility, projects infeasible actions onto the nearest feasible blocklength, and reserves sufficient budget for the remaining sensors through a future-budget guard.

\item We demonstrate through extensive simulations that the proposed Knapsack-DRL framework reduces power consumption while reliably satisfying robust feasibility constraints. The proposed method is evaluated against representative robust and non-robust safe-DRL, rule-based, and value-based DRL resource-allocation schemes.

\end{itemize}

The remainder of the paper is organized as follows. Section~\ref{system model} presents the WNCS system model, including the communication architecture, finite-blocklength transmission model, PAoI reliability metric, schedulability requirement, and imperfect CSI model. Section~\ref{problem formulation} formulates the robust resource allocation problem under CSI uncertainty. Section~\ref{opt_theory} develops the model-based uncertainty reformulation and derives the corresponding robust feasible action space. Section~\ref{sec:knapsack_drl} presents the proposed Knapsack-DRL framework, including the multiple-choice knapsack formulation, sequential allocation structure, and teacher-based safety mechanism. Section~\ref{sec:performance_evaluation} provides the simulation setup and performance evaluation under imperfect CSI. Finally, Section~\ref{sec:conclusion} concludes the paper.

\section{System Model}
\label{system model}

\begin{figure}
    \centering
    \includegraphics[width=0.9\linewidth]{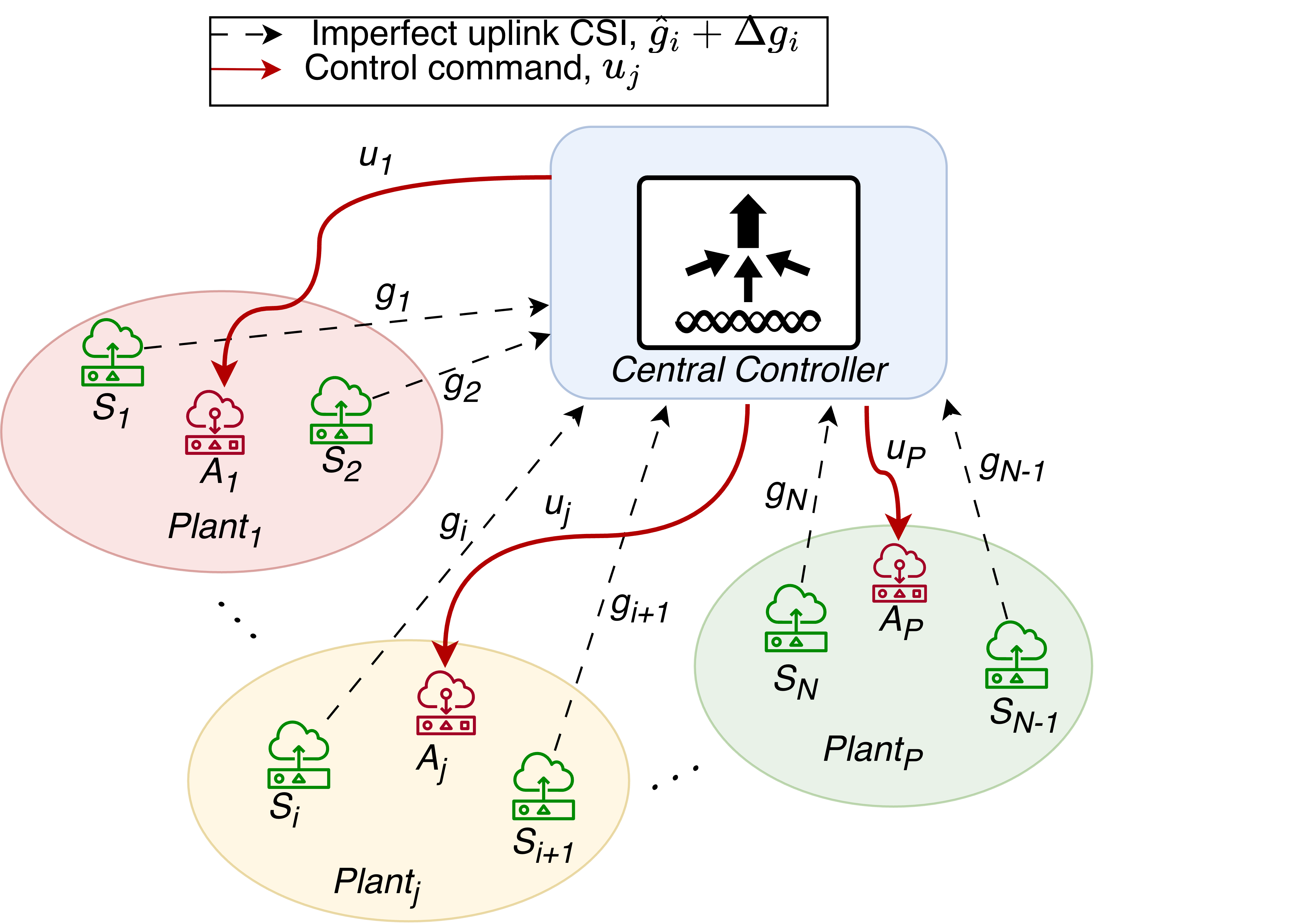}
    \vspace{-1mm}
    \caption{Overview of the WNCS setup under Imperfect CSI.}
    \label{fig:system_model}
\end{figure}

We consider a WNCS comprising $N$ sensor nodes that periodically sample the states of multiple plants and transmit the resulting status updates to a central controller over a shared wireless channel, as illustrated in Fig.~\ref{fig:system_model}. Each sensor node is equipped with a single antenna. Sensor node $i \in \{1,2,\dots,N\}$ transmits status update packets of fixed size $L_i$ bits using $m_i$ channel symbols, referred to as the blocklength. Packet errors are modeled as a Bernoulli random process. The sampling period, blocklength, packet transmission delay, and transmit power of sensor node $i$ are denoted by $h_i$, $m_i$, $d_i$, and $W_{\mathrm{tx},i}$, respectively. 

We adopt Time Division Multiple Access (TDMA) as the channel access mechanism because it provides deterministic and bounded transmission delays, making it well suited to industrial control applications \cite{ISA1002011}. Time is organized into frames consisting of multiple time slots. The first slot of every frame is reserved for a beacon signal transmitted by the controller for network synchronization and scheduling. Each sensor node is allocated a dedicated time slot for transmission together with node-specific parameters, including its transmit power, blocklength, and sampling period. Transmissions from different sensor nodes do not overlap. The network monitors reliability through packet error rates. Each sensor node can operate in active, sleep, or transient mode. Because energy consumption is dominated by packet transmission in the active mode, the subsequent analysis focuses on active-mode power consumption.

Next, we introduce the channel model under imperfect CSI, derive the PAoI violation probability, and present the power-consumption model and schedulability constraint under finite-blocklength transmission.

\subsection{Channel Model under CSI Uncertainty} 

Resource-allocation studies commonly assume that perfect channel state information (CSI) is available at the network nodes. In practice, however, CSI is imperfect because of channel-estimation errors, quantization, feedback delays, and feedback errors. Let $g_i$ denote the actual channel gain between sensor node $i$ and the controller. The controller has access only to an estimate $\hat{g}_i$, which may be outdated or corrupted by estimation and feedback errors. Accordingly, the actual channel is modeled as 
\begin{equation} 
g_i = \hat{g}_i + \Delta g_i, 
\label{eq:channel_model} 
\end{equation} 
where $\Delta g_i$ represents the residual CSI error. 

We consider an imperfect CSI setting in which the distribution family of the residual error is known, whereas its statistical parameters are unknown. Specifically, the CSI error is modeled as a zero-mean complex Gaussian random variable, i.e., $\Delta g_i \sim \mathcal{CN}(0,\sigma_{e,i}^2),$ where $\sigma_{e,i}^2$ denotes the CSI error variance \cite{li2017novel}, \cite{wang2012joint}. Rather than assuming that $\sigma_{e,i}^2$ is perfectly known a priori, we estimate it from the available channel observations and update the estimate as new observations become available during learning.

\subsection{PAoI Violation Probability}

The age of information (AoI) measures the elapsed time since the generation of the most recently received status update. The peak age of information (PAoI) is the maximum AoI immediately before the successful reception of a new update and, therefore, captures the worst information freshness within an update cycle. The PAoI violation probability for sensor node $i$ is formulated as
\begin{equation}
\Pr\!\big[A_i(h_i, d_i(m_i), p_i) \ge \alpha \big] \le 1-\delta,
\label{eq:paoi_violation_probability}
\end{equation}
where $A_i$ denotes the PAoI of node $i$, which depends on the sampling period $h_i$, transmission delay $d_i(m_i)$ which is a function of the blocklength $m_i$, and packet error probability $p_i$; $\alpha$ denotes the maximum tolerable PAoI, and $(1-\delta)$ is the maximum allowable PAoI violation probability. Under the Bernoulli packet-error model, the PAoI violation constraint can be equivalently expressed as
\begin{equation}
\left[
p_i(g_i,m_i,W_{\mathrm{tx},i})
\right]^{\left\lfloor \frac{\alpha - d_i(m_i)}{h_i} \right\rfloor} \le 1-\delta,
\label{eq:paoi_bernoulli_constraint}
\end{equation}
where $d_i(m_i)=\frac{m_i}{B}$ and $B$ denotes the system bandwidth \cite{Berire2025SafeDRLPAoI}.

Under the finite blocklength regime, the achievable coding rate of node $i$, measured in bits per channel use, is approximated as \cite{Ali2024OTDRLURLLCWNCS}
\begin{equation}
R_i \approx \log_2(1+\gamma_i) -
\sqrt{\frac{V_i}{m_i}}
\frac{Q^{-1}(p_i)}{\ln 2},
\label{eq:fbl_rate}
\end{equation}
where $\gamma_i$ is the received signal-to-noise ratio (SNR), $V_i=1-(1+\gamma_i)^{-2}$ is the channel dispersion, and $Q^{-1}(\cdot)$ denotes the inverse Gaussian Q-function.

Under imperfect CSI, the received SNR is random and is given by $\gamma_i=\frac{W_{\mathrm{tx},i}|\hat g_i+\Delta g_i|^2}{\sigma^2},$ where $\sigma^2$ is the noise power. Consequently, the decoding reliability condition must be enforced probabilistically under CSI uncertainty. Using the approximation $V_i \approx 1$, the packet error probability associated with a given blocklength–power pair $(m_i,W_{\mathrm{tx},i})$ is expressed as
\begin{equation}
\begin{aligned}
p_i(g_i,m_i,W_{\mathrm{tx},i})
&=
Q\Bigg(
\sqrt{m_i}
\Bigg[
\ln\left(
1+
\frac{W_{\mathrm{tx},i}|g_i|^2}{\sigma^2}
\right) \\
&\qquad\qquad
-
\frac{\ln(2)L_i}{m_i}
\Bigg]
\Bigg).
\end{aligned}
\label{eq:packet_error_power}
\end{equation}

Since $\Delta g_i$ is random, satisfying the PAoI reliability condition for a single estimated channel realization does not guarantee reliability over the actual channel. We therefore impose the PAoI requirement as the following chance constraint:
\begin{equation}
\Pr_{\Delta g_i}
\left(
\left[
p_i(\hat g_i+\Delta g_i,m_i,W_{\mathrm{tx},i})
\right]^{
\left\lfloor
\frac{\alpha-\frac{m_i}{B}}{h_i}
\right\rfloor
}
\le
1-\delta
\right)
\ge
1-\epsilon_{\mathrm{CSI}},
\label{eq:paoi_chance_constraint}
\end{equation}
where $\epsilon_{\mathrm{CSI}}\in(0,1)$ denotes the CSI-outage tolerance, i.e., the maximum allowable probability that the PAoI reliability requirement is violated because of the random CSI error. Thus, the inner condition enforces the PAoI reliability requirement for a given channel realization, whereas the outer probability ensures that this condition holds with probability at least $1-\epsilon_{\mathrm{CSI}}$ over the CSI uncertainty.

\subsection{Power Consumption Model}

Efficient power management is essential for sustaining the long-term operation of battery-powered sensor nodes. During packet transmission, the active-mode power consumption of node $i$ consists of its transmit power and circuit power.  Because node $i$ remains active for  $d_i(m_i)=\frac{m_i}{B}$ seconds within each sampling 
period $h_i$, its average power consumption is given by \cite{Berire2025SafeDRLPAoI}
\begin{equation}
    W_i\left(h_i,m_i,W_{\mathrm{tx},i}\right)
    =\frac{\left(W_{\mathrm{tx},i}+W_i^{\mathrm{c}}\right)m_i}{B h_i},
    \label{eq:average_power}
\end{equation}
where $W_i^{\mathrm{c}}$ denotes the circuit power consumed in the active mode. This model focuses on active-mode energy consumption, which is assumed to dominate the sleep- and transient-mode consumption.

\subsection{Schedulability Constraint}

A schedulability constraint is required to ensure that the transmissions of all sensor nodes sharing the wireless medium can be completed within the available communication resources. We assume that packet transmissions are scheduled according to the earliest-deadline-first (EDF) policy. For sensor node $i$, the ratio $\frac{d_i(m_i)}{h_i}$ represents its channel utilization. Under the adopted periodic-transmission model, the aggregate channel utilization must not exceed the available utilization budget \cite{Berire2025SafeDRLPAoI}. Consequently, the schedulability constraint is given by
\begin{equation}
\sum_{i=1}^{N}\frac{m_i}{Bh_i}\le \beta,
\label{eq:schedulability_constraint}
\end{equation}
where $\beta$, with $0 < \beta \leq 1$, denotes the maximum fraction of the communication resources available for sensor transmissions. 

\section{Problem Formulation}
\label{problem formulation}

In this section, we formulate the joint optimization problem for ultra-reliable WNCSs operating in the finite blocklength regime under imperfect CSI. The objective is to minimize the total average power consumed by the network while satisfying the blocklength, sampling-period, transmit-power, PAoI reliability, and schedulability constraints. The problem is formulated as follows:

\begin{subequations}\label{prob}
\small
\begin{align}
\min_{\{h_i,m_i,W_{\mathrm{tx},i}\}_{i=1}^{N}} 
\quad
& \sum_{i=1}^{N} 
\left(
W_{\mathrm{tx},i} 
+ W_i^{\mathrm{c}}
\right)
\frac{m_i}{B h_i}
\label{prob:a}
\\[4pt]
\text{s.t.} \quad 
& m_i \le M_{\mathrm{th}}, 
\quad \forall i \in \{1,\ldots,N\}
\label{prob:b}
\\[4pt]
& 0 < h_i \le 
\left(\alpha - \frac{m_i}{B}\right),
\quad \forall i \in \{1,\ldots,N\}
\label{prob:c}
\\[4pt]
& 0 < W_{\mathrm{tx},i} \le W_{\mathrm{tx}}^{\max},
\quad \forall i \in \{1,\ldots,N\}
\label{prob:d}
\\[4pt]
&
\begin{aligned}
\Pr_{\Delta g_i}\!\Bigg(
&
\left[
p_i\!\left(
\hat g_i+\Delta g_i,
m_i,
W_{\mathrm{tx},i}
\right)
\right]^{
\left\lfloor
\frac{\alpha-\frac{m_i}{B}}{h_i}
\right\rfloor
}
\\
&\le
1-\delta
\Bigg)
\ge
1-\epsilon_{\mathrm{CSI}},
\quad \forall i \in \{1,\ldots,N\}
\end{aligned}
\label{prob:e}
\\[4pt]
& \sum_{i=1}^{N}
\frac{m_i}{B h_i}
\le \beta .
\label{prob:f}
\end{align}
\end{subequations}
\normalsize
The decision variables are the
sampling period $h_i$, transmit power $W_{\mathrm{tx},i}$, and
blocklength $m_i$, for all nodes $i \in [1,N]$. The objective function in \eqref{prob:a} minimizes the total average power consumed by the network, including both transmit and active-mode circuit power. Constraint \eqref{prob:b} restricts the integer-valued blocklength to the admissible range determined by the maximum blocklength $M_{\mathrm{th}}$. Constraint \eqref{prob:c} ensures that the sum of the transmission delay and sampling period remains within the tolerable PAoI threshold. \eqref{prob:d} limits the transmit power of each node to the available power budget $W_{\mathrm{tx}}^{\max}$. Constraint \eqref{prob:e} imposes the PAoI reliability requirement in the presence of CSI uncertainty. Finally, constraint \eqref{prob:f} ensures that the aggregate channel utilization of all sensor nodes does not exceed the schedulability budget.

Problem (\ref{prob}) is a mixed-integer nonlinear chance-constrained optimization problem. Its difficulty arises from the discrete blocklength variables, the nonlinear coupling among the sampling periods, blocklengths, and transmit powers, the floor operator in the PAoI constraint, and the random CSI error. Moreover, the schedulability constraint couples resource-allocation decisions across all sensor nodes. In the following section, we derive a deterministic robust reformulation of the PAoI chance constraint and use the resulting structure to reduce the original problem to a discrete blocklength-allocation problem.

\section{Model-Based CSI Uncertainty Formulation}
\label{opt_theory}

In this section, we derive a tractable model-based reformulation of the resource-allocation problem under imperfect CSI. We first represent the CSI estimation error probabilistically and apply Bernstein’s inequality to obtain a deterministic lower bound on the random channel-power gain. Exploiting the monotonic dependence of the packet error probability on the channel-power gain, we then use this lower bound to construct a conservative packet error probability and replace the probabilistic PAoI reliability constraint with a deterministic robust condition. Then, we derive the optimality conditions for the sampling period and transmit power, thereby reducing the original joint optimization problem to a discrete resource-allocation problem.

\subsection{Bernstein Inequality based Robust Constraint Derivation}

Under imperfect CSI, the PAoI reliability constraint depends on the random channel-power gain $|\hat g_i+\Delta g_i|^2$, making the chance constraint difficult to handle directly. To derive a tractable sufficient condition, we first express the random channel-power gain as a quadratic function of a standard complex Gaussian random variable. Bernstein’s inequality is then used to obtain a deterministic lower bound that holds with a prescribed probability. Because the packet error probability is monotonically decreasing in the channel-power gain, this lower bound induces a conservative upper bound on the packet error probability, which is used to replace the original chance-constrained PAoI reliability condition with a deterministic robust constraint.

The following Bernstein's inequality is used to transform the channel-power uncertainty into a deterministic lower bound.
\begin{lemma}\textit{(Bernstein's Inequality \cite{Zhang2019AmbientBackscatter,Le2017RobustSWIPT})}
\label{lem:bernstein_general}
Let $f(\mathbf{x})=\mathbf{x}^H\mathbf{Y}\mathbf{x}+ 2\operatorname{Re}\{\mathbf{x}^H\mathbf{u}\},$
where $\operatorname{Re}\{\cdot\}$ denotes the real part, $\mathbf{Y}\in\mathbb{H}^{N\times N}$ is a complex Hermitian matrix, $\mathbf{x}\sim\mathcal{CN}(\mathbf{0},\mathbf{I}_N)$ is a standard circularly symmetric complex Gaussian random vector with zero mean and unit variance, and $\mathbf{u}\in\mathbb{C}^{N\times 1}$. Then, for any $\varrho>0$, the following statement holds:
\begin{equation}
\begin{aligned}
\Pr[f(\mathbf{x}) \ge {}&
  \operatorname{Tr}(\mathbf{Y})
  - \sqrt{2\varrho}\sqrt{\|\mathbf{Y}\|_F^2 + 2\|\mathbf{u}\|^2} \\
  &-\varrho c^+(\mathbf{Y})] \ge 1-e^{-\varrho}.
\end{aligned}
\label{eq:bernstein_general_lemma}
\end{equation}
where
$ c^+(\mathbf{Y}) = \max\{\lambda_{\max}(-\mathbf{Y}),0\},$ $\lambda_{\max}(-\mathbf{Y})$ denotes the maximum eigenvalue of $-\mathbf{Y}$, and $\|\cdot\|_F$ and $\|\cdot\|$ denote the Frobenius norm and the Euclidean norm, respectively.
\end{lemma}

To apply Lemma~\ref{lem:bernstein_general}, the CSI error is expressed as $\Delta g_i=\sigma_{e,i}e_i$, where $e_i\sim\mathcal{CN}(0,1)$ is a standard circularly symmetric complex Gaussian random variable. The random channel-power gain $|\hat g_i+\Delta g_i|^2$ can then be written as a quadratic function of the Gaussian error term:
\begin{equation}
|\hat g_i+\Delta g_i|^2
=
|\hat g_i|^2
+
f_i(e_i),
\label{eq:channel_power_fi}
\end{equation}
where
\begin{equation}
f_i(e_i)= e_i^H Y_i e_i + 2\operatorname{Re}\{e_i^H u_i\},
\qquad
Y_i=\sigma_{e,i}^2,
\quad
u_i=\sigma_{e,i}\hat g_i .
\label{eq:fi_def_compact}
\end{equation}

This has the quadratic form required by Lemma~\ref{lem:bernstein_general}. Therefore, Bernstein's inequality can be applied to obtain a deterministic lower bound on the random channel-power gain. In the considered scalar channel case, since $Y_i=\sigma_{e,i}^2\ge0$, the eigenvalue-dependent term in Lemma~\ref{lem:bernstein_general} vanishes. As a result, the following probabilistic lower bound is obtained:

\begin{equation}
\Pr_{\Delta g_i}
\left(
|\hat g_i+\Delta g_i|^2
\ge
G_{\mathrm{B},i}
\right)
\ge
1-\epsilon_{\mathrm{CSI}},
\label{eq:GB_probability}
\end{equation}
where the Bernstein effective channel power is defined as
\begin{equation}
\begin{aligned}
G_{\mathrm{B},i}
={}&
|\hat g_i^{}|^2
+
\hat\sigma_{e,i}^2
\\
&-
\sqrt{-2\ln\epsilon_{\mathrm{CSI}}}
\sqrt{
\hat\sigma_{e,i}^4
+
2\hat\sigma_{e,i}^2|\hat g_i^{}|^2
}.
\end{aligned}
\label{eq:GB_def}
\end{equation}

Here, $\hat\sigma_{e,i}^2$ denotes the estimate of the channel estimation error variance. Since the packet error probability in \eqref{eq:packet_error_power} is monotonically decreasing in $|g_i|^2$, replacing the random channel-power gain with $G_{\mathrm{B},i}$ yields a conservative packet error probability. Accordingly, the Bernstein-based packet error probability is given by

\begin{equation}
\begin{aligned}
&p_i^{\mathrm{B}}(G_{\mathrm{B},i},m_i,W_{\mathrm{tx},i})
=\\[-1pt]
&Q\Bigg(
\sqrt{m_i}
\Bigg[
\ln\Bigg(
1+
\frac{
W_{\mathrm{tx},i}G_{\mathrm{B},i}
}{\sigma^2}
\Bigg)
-
\frac{\ln(2)L_i}{m_i}
\Bigg]
\Bigg).
\end{aligned}
\label{eq:pB_def}
\end{equation}

Thus, with probability at least $1-\epsilon_{\mathrm{CSI}}$, the packet error probability under the true channel is upper bounded by the Bernstein-based conservative packet error probability. Therefore, satisfying
\begin{equation}
\left[
p_i^{\mathrm{B}}(G_{\mathrm{B},i},m_i,W_{\mathrm{tx},i})
\right]^{
\left\lfloor
\frac{\alpha-\frac{m_i}{B}}{h_i}
\right\rfloor
}
\le
1-\delta.
\label{eq:robust_paoi_constraint}
\end{equation}
ensures that the original PAoI reliability requirement holds with probability at least $1-\epsilon_{\mathrm{CSI}}$ with respect to the CSI-error variance estimate $\hat{\sigma}_{e,i}^{2}$.

The deterministic robust counterpart of Problem~\eqref{prob} is obtained by replacing the original probabilistic PAoI reliability constraint with \eqref{eq:robust_paoi_constraint}. The objective function and the blocklength, sampling-period, transmit-power, and schedulability constraints remain unchanged.
\vspace{-1em}
\subsection{Optimality Conditions}

We next derive the optimality conditions of the deterministic robust problem to eliminate the sampling-period and transmit-power variables. We first express the optimal sampling period in terms of the blocklength $m_i$ and a positive integer $k_i$. We then derive the optimal transmit power as the minimum transmit power that satisfies the robust PAoI constraint for a given $(m_i,k_i)$. Finally, we characterize the optimal value of $k_i$ that satisfies the robust PAoI requirement under the maximum transmit-power constraint.

\begin{lemma}
\label{lem:paoi_optimality}
For a given blocklength $m_i$, the optimal sampling period is
\begin{equation}
h_i^*
=
\frac{\alpha-\frac{m_i}{B}}{k_i},
\end{equation}
where $k_i$ is a positive integer.
\end{lemma}

\begin{IEEEproof}
The lemma is proven by contradiction \cite{Berire2025SafeDRLPAoI}. Suppose that $\frac{\alpha-\frac{m_i}{B}}{h_i^*}$ is not a positive integer. Since the PAoI constraint depends on this term through the floor operation, $h_i^*$ can be increased slightly while keeping the floor term unchanged. This increase does not violate the sampling-period feasibility condition and decreases the channel utilization $\frac{d_i(m_i)}{h_i^*}$, so the schedulability constraint also remains satisfied. Moreover, the objective function in \eqref{prob:a} decreases because the average power consumption is inversely proportional to $h_i$. This contradicts the optimality of $h_i^*$. Therefore, the ratio must be a positive integer, which is denoted by $k_i$.
\end{IEEEproof}

By using Lemma~\ref{lem:paoi_optimality}, the floor term in the robust PAoI constraint can be replaced by $k_i$, and substituting $h_i^*$ into the objective function in \eqref{prob:a} eliminates the sampling period $h_i$ from the objective.

\begin{lemma}
\label{lem:wtx_opt}
For given $m_i$ and $k_i$, the optimal transmit power is the minimum transmit power that satisfies the robust PAoI constraint, and is given by
\begin{equation}
\begin{aligned}
W_{\mathrm{tx},i}^*
&=
W_{\mathrm{tx},i}^{\mathrm{B}}(m_i,k_i)
\\[-1mm]
&\hspace{-5mm}=
\frac{\sigma^2}{G_{\mathrm{B},i}}
\Bigg[
\exp\Bigg(
\frac{
Q^{-1}\left((1-\delta)^{1/k_i}\right)
}{\sqrt{m_i}}
+
\frac{\ln(2)L_i}{m_i}
\Bigg)
-1
\Bigg].
\end{aligned}
\label{eq:wtx_B_mk}
\end{equation}
\end{lemma}

\begin{IEEEproof}
After substituting $h_i^*$ into the objective function in \eqref{prob:a}, the objective is affine and monotonically increasing in $W_{\mathrm{tx},i}$ for fixed $m_i$ and $k_i$. Therefore, the optimal transmit power is the smallest value satisfying the robust PAoI constraint. From \eqref{eq:robust_paoi_constraint}, this is equivalent to requiring $p_i^{\mathrm{B}}(G_{\mathrm{B},i},m_i,W_{\mathrm{tx},i})\le (1-\delta)^{1/k_i}$. Since the Gaussian Q-function is monotonically decreasing, substituting \eqref{eq:pB_def} and solving this inequality with respect to $W_{\mathrm{tx},i}$ yields \eqref{eq:wtx_B_mk}. 
\end{IEEEproof}

By using Lemma~\ref{lem:wtx_opt}, the transmit power $W_{\mathrm{tx},i}$ is eliminated by replacing it with $W_{\mathrm{tx},i}^{\mathrm{B}}(m_i,k_i)$.

\begin{lemma}
\label{lem:ki_opt}
The optimal value of $k_i$, denoted by $k_i^*$, is given by
\begin{equation} 
\footnotesize 
\begin{aligned} & k_i^*(m_i)= \\[-2pt] & \max\left\{ 1, \left\lceil \frac{ \ln(1-\delta) } { \ln Q\left( \sqrt{m_i} \left[ \ln\left( 1+ \frac{W_{\mathrm{tx}}^{\max}G_{\mathrm{B},i}}{\sigma^2} \right) - \frac{\ln(2)L_i}{m_i} \right] \right) } \right\rceil \right\}. 
\end{aligned} 
\label{eq:ki_star_bernstein} 
\end{equation}
\end{lemma}

\begin{IEEEproof}
After substituting the optimal sampling period from Lemma~\ref{lem:paoi_optimality}, the objective function is monotonically increasing with respect to $k_i$ for a fixed blocklength $m_i$. Therefore, the optimal $k_i$ must be the smallest positive integer that satisfies the robust PAoI constraint and the transmit-power feasibility condition.

For a given $m_i$, the smallest feasible $k_i$ is obtained by using the maximum allowable transmit power $W_{\mathrm{tx}}^{\max}$ in the Bernstein-based packet error probability. Substituting $W_{\mathrm{tx},i}=W_{\mathrm{tx}}^{\max}$ into the robust PAoI constraint and solving the resulting inequality with respect to $k_i$ gives the lower bound inside the ceiling operator in \eqref{eq:ki_star_bernstein}. Since $k_i$ must be a positive integer, the ceiling operation is applied and $k_i\geq 1$ is enforced.
\end{IEEEproof}

Using the optimality conditions derived above, the sampling period $h_i$ is replaced by its optimal expression in terms of $m_i$ and $k_i^*(m_i)$, while the transmit power $W_{\mathrm{tx},i}$ is replaced by the minimum robust transmit power given by 
\vspace{-0.5mm}
\begin{flalign} & W_{\mathrm{tx},i}^{\mathrm{B},*}(m_i) = && \nonumber \\[-2pt] & \hspace{0.04\columnwidth} \frac{\sigma^2}{G_{\mathrm{B},i}} \left[ \exp\left( \frac{ Q^{-1}\left((1-\delta)^{1/k_i^*(m_i)}\right) }{\sqrt{m_i}} + \frac{\ln(2)L_i}{m_i} \right) -1 \right]. && \label{eq:bernstein_tx_power_star} \end{flalign}
Hence, both $h_i$ and $W_{\mathrm{tx},i}$ are eliminated, and the only remaining decision variable for each node is the blocklength $m_i$. Therefore, the original problem is reduced to
\begin{subequations}\label{prob:reduced}
\begin{align}
\min_{\{m_i\}} \quad
& \sum_{i=1}^{N} 
\left(
W_{\mathrm{tx},i}^{\mathrm{B},*}(m_i) + W_i^{\mathrm{c}}
\right)
\frac{m_i k_i^*(m_i)}{B\alpha - m_i}
\label{prob:reduced_obj} \\
\text{s.t.} \quad
& 1 \le m_i \le M_{\text{th}}, \quad \forall i \in \{1,\ldots,N\},
\label{prob:reduced_m} \\
& m_i < B\alpha, \quad \forall i \in \{1,\ldots,N\},
\label{prob:reduced_alpha} \\
& W_{\mathrm{tx},i}^{\mathrm{B},*}(m_i) \le W_{\mathrm{tx}}^{\max}, \quad \forall i \in \{1,\ldots,N\},
\label{prob:reduced_power} \\
& \sum_{i=1}^{N}
\frac{m_i k_i^*(m_i)}{B\alpha - m_i}
\le \beta.
\label{prob:reduced_sched}
\end{align}
\end{subequations}

In Problem~\eqref{prob:reduced}, the only remaining decision variables are the blocklengths $m_i$ for all nodes $i\in\{1,\ldots,N\}$, while $k_i^*(m_i)$ is determined as a function of $m_i$ and the effective channel-power lower bound $G_{\mathrm{B},i}$ obtained using the Bernstein inequality. The objective in~\eqref{prob:reduced_obj} is obtained from the original objective~\eqref{prob:a} after substituting the optimal sampling period and the Bernstein-based transmit power. The original probabilistic PAoI constraint~\eqref{prob:e} is incorporated through the construction of $k_i^*(m_i)$ and $W_{\mathrm{tx},i}^{\mathrm{B},*}(m_i)$. Constraint~\eqref{prob:reduced_m} corresponds to the original blocklength constraint~\eqref{prob:b}, while constraint~\eqref{prob:reduced_alpha} follows from the sampling-period feasibility condition in~\eqref{prob:c}. Constraint~\eqref{prob:reduced_power} corresponds to the original transmit-power constraint~\eqref{prob:d}, expressed in terms of $W_{\mathrm{tx},i}^{\mathrm{B},*}(m_i)$. Finally, constraint~\eqref{prob:reduced_sched} is obtained from the original schedulability constraint~\eqref{prob:f} after replacing $h_i$ with its optimal expression.

\section{Knapsack-DRL-Based Resource Allocation}
\label{sec:knapsack_drl}

In this section, we introduce the proposed Knapsack-DRL based resource allocation framework to solve the reduced problem in~\eqref{prob:reduced}. The framework comprises two main components: a multiple-choice knapsack problem (MCKP) reformulation and a sequential DRL-based allocation mechanism with teacher–student feasibility control. The MCKP reformulation expresses the resource allocation as a discrete blocklength selection problem in which one blocklength is assigned to each sensor node subject to a common schedulability budget. The Knapsack-DRL stage then learns to allocate blocklengths sequentially, while the teacher verifies and, when necessary, corrects each proposed action before execution. By combining learning-based sequential decision-making with model-based feasibility enforcement, the proposed framework avoids repeatedly solving the underlying combinatorial problem at every scheduling frame while ensuring that the executed actions satisfy the deterministic robust constraints under imperfect CSI.

The proposed framework is developed in two stages. Section~\ref{subsec:mckp_formulation} reformulates the reduced resource-allocation problem as an MCKP, whereas Section~\ref{subsec:knapsack_drl_stage} presents the sequential Knapsack-DRL algorithm and its teacher-based feasibility mechanism.

\subsection{Multiple-Choice Knapsack Formulation}
\label{subsec:mckp_formulation}

The reduced optimization problem in~\eqref{prob:reduced} can be reformulated as an MCKP. In this formulation, each sensor node constitutes an item class, and every feasible blocklength of that node corresponds to an item within the class. The schedulability budget acts as the knapsack capacity, the schedulability load associated with a blocklength acts as its item weight, and the corresponding average power consumption acts as its item cost. Because exactly one blocklength must be assigned to each sensor node, the resulting formulation follows the standard MCKP structure, in which one item is selected from every class subject to a common capacity constraint \cite{Li2024ChanceConstrainedMCKP}.

Let $\mathcal{M}_i$ denote the candidate blocklength set of sensor node $i$, defined as
\begin{equation}
\mathcal{M}_i =
\left\{
m_i \in \{1, 2,\dots,M_{\mathrm{th}}\}
:
m_i < B\alpha
\right\}.
\end{equation}
The condition $m_i < B\alpha$ ensures that the denominator of the scheduling load term $\frac{m_i k_i^*(m_i)}{B\alpha-m_i}$ in~\eqref{prob:reduced_sched} remains positive. This condition is consistent with the original sampling-period feasibility constraint in~\eqref{prob:c}, since $0<h_i\leq \alpha-\frac{m_i}{B}$ requires $m_i<B\alpha$.

Based on the reduced formulation in~\eqref{prob:reduced}, a candidate blocklength must also satisfy the reduced transmit-power constraint in~\eqref{prob:reduced_power}. Therefore, the robust feasible blocklength set of node $i$ is defined as
\begin{equation}
\mathcal{M}_i^{\mathrm{rob}}
=
\left\{
m_i \in \mathcal{M}_i
\,:\,
W_{\mathrm{tx},i}^{\mathrm{B},*}(m_i)
\le
W_{\mathrm{tx}}^{\max}
\right\}.
\label{eq:robust_feasible_set}
\end{equation}

For each candidate $m_i\in\mathcal{M}_i^{\mathrm{rob}}$, the scheduling load is the term appearing in the reduced schedulability constraint~\eqref{prob:reduced_sched}, and is given by
\begin{equation}
\ell_i(m_i) = \frac{m_i k_i^*(m_i)}{B\alpha-m_i}.
\label{eq:mckp_item_weight}
\end{equation}

The power-related allocation cost is defined as
\begin{equation}
J_i(m_i)= \left(W_{\mathrm{tx},i}^{\mathrm{B},*}(m_i) + W_i^{\mathrm{c}}\right)\ell_i(m_i).
\end{equation}
Here, $\ell_i(m_i)$ represents the scheduling resource consumed by blocklength $m_i$, whereas $J_i(m_i)$ represents the cost contribution of node $i$ for the selected blocklength.

Using these definitions, the reduced allocation problem is written as
\begin{subequations}
\label{prob:mckp_form}
\begin{align}
\min_{\{m_i\}} \quad & \sum_{i=1}^{N} J_i(m_i)
\label{prob:mckp_form_a}
\\
\text{s.t.} \quad
& m_i \in \mathcal{M}_i^{\mathrm{rob}},
\quad \forall i \in \{1,\dots,N\},
\label{prob:mckp_form_b}
\\
& \sum_{i=1}^{N} \ell_i(m_i) \le \beta.
\label{prob:mckp_form_c}
\end{align}
\end{subequations}

\begin{lemma}
\label{lem:mckp_equivalence}
Problem~\eqref{prob:mckp_form} can be formulated as a multiple-choice knapsack problem \cite{Li2024ChanceConstrainedMCKP,Szkaliczki2025MCKP}.
\end{lemma}

\begin{IEEEproof}
An MCKP consists of a set of item classes, from each of which exactly one item must be selected under a common capacity constraint \cite{Li2024ChanceConstrainedMCKP,Szkaliczki2025MCKP}. In Problem~\eqref{prob:mckp_form}, each sensor node $i$ defines one item class, and each feasible blocklength candidate $m_i\in\mathcal{M}_i^{\mathrm{rob}}$ represents an item in that class. Constraint~\eqref{prob:mckp_form_b} requires the selection of exactly one feasible blocklength for each node. The scheduling load $\ell_i(m_i)$ acts as the item weight, the utilization budget $\beta$ in~\eqref{prob:mckp_form_c} acts as the knapsack capacity, and $J_i(m_i)$ is the corresponding item cost. Therefore, minimizing~\eqref{prob:mckp_form_a} subject to~\eqref{prob:mckp_form_b}--\eqref{prob:mckp_form_c} has the structure of an MCKP.
\end{IEEEproof}

The MCKP is NP-hard, and exact solution methods such as dynamic programming or branch-and-bound may become computationally expensive as the number of sensor nodes and candidate blocklengths increases \cite{TapiaOnate2026Hybrid}. Moreover, in a WNCS with time-varying channel conditions, the resulting knapsack-type problem must be solved whenever the CSI and its uncertainty estimates change. Repeatedly solving the resulting combinatorial problem may therefore be unsuitable for low-latency resource allocation. This motivates a learning-based policy that models the MCKP as a sequential decision-making problem and learns to allocate blocklengths through interaction with the environment. 
Therefore, the following stage uses a sequential DRL model with teacher-based action correction.

\subsection{Knapsack-DRL Stage}
\label{subsec:knapsack_drl_stage}

The Knapsack-DRL stage solves the MCKP-based problem in~\eqref{prob:mckp_form} through sequential decision making \cite{Zhang2025KnapsackRL}, avoiding the need to solve the combinatorial problem from scratch at every scheduling frame. The DRL agent assigns blocklengths to sensor nodes sequentially based on the current CSI and remaining schedulability budget. A teacher--student feasibility mechanism verifies each proposed action and corrects it when it violates the robust transmit-power or remaining-budget constraints, or leaves insufficient resources for the unscheduled nodes.

In the proposed method, one episode corresponds to one complete resource allocation frame. Within each episode, the nodes are processed sequentially. At decision step $i$, the agent selects a blocklength for node $i$, after which the schedulability budget is updated before proceeding to node $i+1$. Consequently, the action selected for the current node affects the feasible action spaces of all subsequent nodes. The current CSI estimates are used to construct the DRL state and feasible action sets at each scheduling frame $t$.

\begin{figure*}[!t]
    \centering
    \includegraphics[width=0.9\linewidth]{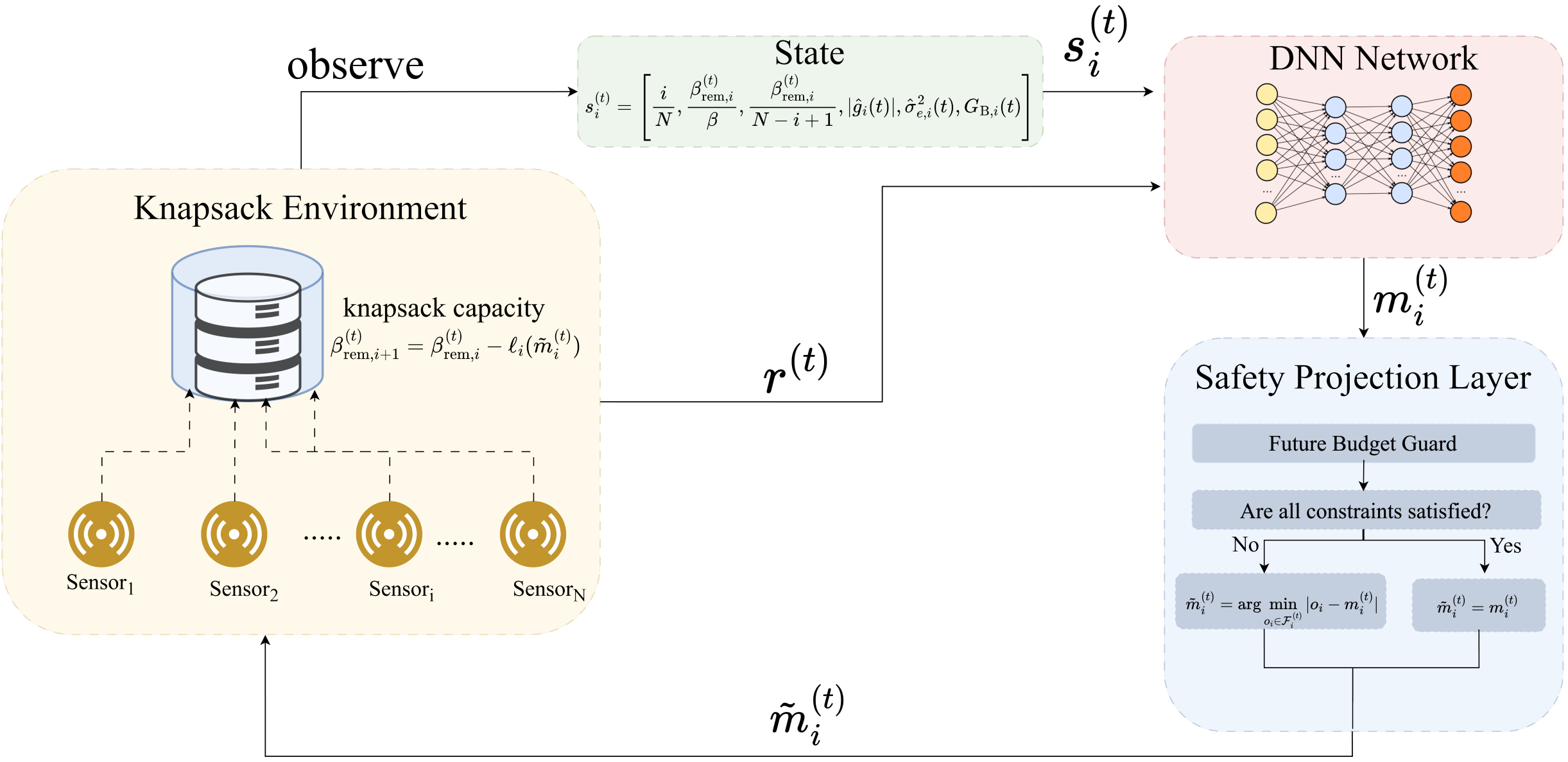}
    \caption{Proposed Knapsack-DRL algorithm.}
    \label{fig:knapsack_drl_diagram}
\end{figure*}

\subsubsection{Sequential Knapsack-DRL Formulation}

The proposed Knapsack-DRL algorithm represents the resource allocation problem as a finite-horizon Markov decision process. The horizon length is equal to the number of sensor nodes $N$. At decision step $i$, the agent observes the allocation status, the remaining schedulability budget, and available CSI information. It then selects a blocklength candidate for that node. This follows the reinforcement learning view of knapsack problems, where item selection is modeled as a sequential decision-making process \cite{Zhang2025KnapsackRL}.

At the beginning of time frame $t$, the remaining schedulability budget is initialized as $
\beta_{\mathrm{rem},1}^{(t)}=\beta.
\label{eq:initial_budget}$
At decision step $i$, the student observes $s_i^{(t)}$ and proposes a blocklength $m_i^{(t)}$. The teacher evaluates the proposed action and returns the verified blocklength $\tilde m_i^{(t)}$.
The verified blocklength is then implemented, and the remaining schedulability budget is updated according to
\begin{equation}
\beta_{\mathrm{rem},i+1}^{(t)}
=
\beta_{\mathrm{rem},i}^{(t)}
-
\ell_i(\tilde m_i^{(t)}).
\label{eq:update_budget}
\end{equation}
The subsequent decision is made using the updated residual budget. This procedure continues until all $N$ nodes are assigned blocklengths, requiring the agent to balance the immediate power cost of the current allocation against the resource requirements of the remaining nodes. Excessive budget consumption during the early decision steps may make the later nodes infeasible, whereas overly conservative allocations may result in inefficient power consumption.

\paragraph{State}

At decision step $i$ of time frame $t$, the state is defined as
\begin{equation}
s_i^{(t)}
=
\left(
\frac{i}{N},
\frac{\beta_{\mathrm{rem},i}^{(t)}}{\beta},
\frac{\beta_{\mathrm{rem},i}^{(t) }}{N-i+1},
|\hat g_i(t)|,
\hat\sigma_{e,i}^{2}(t),
G_{\mathrm{B},i}(t)
\right).
\label{eq:drl_state}
\end{equation}
Here, the term $i/N$ indicates the normalized position of the current node in the allocation frame, whereas $\beta_{\mathrm{rem},i}^{(t)}/\beta$ represents the normalized remaining schedulability budget. The term $\beta_{\mathrm{rem},i}^{(t)}/(N-i+1)$ represents the average budget available to the current and remaining unscheduled nodes. Furthermore, $|\hat g_i(t)|$ and $\hat\sigma_{e,i}^{2}(t)$ denote the estimated channel gain and CSI error variance, respectively, and $G_{\mathrm{B},i}{(t)}$ is the Bernstein-based effective channel-power lower bound at time $t$. The state uses normalized quantities instead of only raw variables, which helps the agent learn the relative allocation state rather than memorizing absolute parameter values \cite{Zhang2025KnapsackRL}. Together, these features provide the agent with information about the current node, the progress of the sequential allocation process, the available shared resources, and the degree of CSI uncertainty.

\paragraph{Action}

The student action at decision step $i$ is the proposed blocklength for sensor node $i$:
\begin{equation}
\begin{aligned}
a_i^{(t)}=m_i^{(t)}.
\end{aligned}
\label{eq:drl_action}
\end{equation}
The discrete student action space is the candidate blocklength set $\mathcal{A}_i=\mathcal{M}_i^{\mathrm{rob}}$. The student is allowed to propose any candidate in $\mathcal{M}_i^{\mathrm{rob}}$, while the teacher enforces sequential schedulability through the remaining-budget constraint and the future-budget guard before execution.

\paragraph{Reward}

The reward is designed to reflect the total power-minimization objective while penalizing schedulability violations. After all teacher-verified blocklengths have been determined for scheduling frame $t$, the frame-level reward is defined as

\begin{equation}
\begin{aligned}
r^{(t)}
={}&
-
\sum_{i=1}^{N}
J_i\left(\tilde m_i^{(t)}\right)-
\lambda_{\mathrm{S}}
v_{\mathrm{S}}^{(t)},
\end{aligned}
\label{eq:drl_reward}
\end{equation}
where $\tilde m_i^{(t)}$ is the blocklength verified and executed by the teacher. The binary indicator $v_{\mathrm{S}}^{(t)}$ equals one if the total scheduling load exceeds $\beta$, and zero otherwise. The positive coefficient $\lambda_{\mathrm{S}}$ controls the penalty associated with schedulability violations.

The first term in~\eqref{eq:drl_reward} encourages the selection of low-power allocations, whereas the penalty term discourages infeasible decisions. For an allocation that satisfies teacher-enforced feasibility conditions, the violation indicator is zero, and the reward reduces to the negative total average power cost.

The experience associated with decision step $i$ is represented as
\begin{equation}
e_i^{(t)}
=
\left(
s_i^{(t)},
m_i^{(t)},
\tilde m_i^{(t)},
r^{(t)},
s_{i+1}^{(t)}
\right),
\label{eq:experience_tuple}
\end{equation}
Both the student-proposed blocklength $m_i^{(t)}$ and the teacher-verified blocklength $\tilde m_i^{(t)}$ are stored so that teacher interventions can be monitored. The verified blocklength is used for reward evaluation and environment transition.

\subsubsection{Teacher-Student Feasibility Control}

The teacher-student mechanism is used to maintain feasibility during sequential blocklength allocation. The student DRL agent proposes a blocklength for the current node, while the teacher verifies the action before execution. Since actions may violate schedulability constraints or leave insufficient resources for the remaining nodes, the teacher evaluates both feasibility and future-budget availability. The teacher therefore incorporates both Bernstein-based CSI robustness and a future-budget guard, and projects infeasible actions onto a sequentially feasible blocklength \cite{Berire2025SafeDRLPAoI}.

At decision step $i$ of time frame $t$, the teacher constructs the sequentially feasible action set as
\begin{equation}
\begin{aligned}
\mathcal{F}_{i,\mathrm{seq}}^{(t)}
=
\Bigg\{
o_i\in\mathcal{M}_i^{\mathrm{rob}} \;:\;
&
\ell_i(o_i)
\le
\beta_{\mathrm{rem},i}^{(t)},
\\
&
\beta_{\mathrm{rem},i}^{(t)}
-
\ell_i(o_i)
\ge
L_{\mathrm{future},i}^{\min,(t)}
\Bigg\}.
\end{aligned}
\label{eq:teacher_feasible_set}
\end{equation}

The first condition ensures that the scheduling load of the current action does not exceed the remaining schedulability budget. The second condition is the future-budget guard, which reserves $L_{\mathrm{future},i}^{\min,(t)}$, the aggregate minimum scheduling load needed to assign a robustly feasible blocklength to every unscheduled node. Thus, a current action is rejected if the remaining budget would be insufficient to complete the frame allocation.

If the student-proposed action already belongs to the sequentially feasible set $\mathcal{F}_{i,\mathrm{seq}}^{(t)}$, then the teacher keeps the action unchanged, i.e., $\tilde m_i^{(t)}=m_i^{(t)}$. Otherwise, assuming that $\mathcal{F}_{i,\mathrm{seq}}^{(t)} \neq \emptyset$, the teacher projects the action onto the closest sequentially feasible blocklength:
\begin{equation}
\tilde m_i^{(t)}
=
\arg\min_{o_i\in\mathcal{F}_{i,\mathrm{seq}}^{(t)}}
\left|
o_i
-
m_i^{(t)}
\right|.
\label{eq:teacher_projection}
\end{equation}

If multiple feasible blocklengths have the same distance from the proposed action, the candidate with the lower cost $J_i(o_i)$ is selected. The resulting action $\tilde m_i^{(t)}$ is then implemented instead of the student action $m_i^{(t)}$. In this manner, the teacher prevents infeasible exploration while allowing the student to learn and improve its policy within the robust sequentially feasible action space. 

\subsubsection{Algorithm Description}

The proposed Knapsack-DRL algorithm, shown in Fig.~\ref{fig:knapsack_drl_diagram}, combines sequential DRL-based blocklength selection with teacher-based feasibility control. The student learns a cost-efficient blocklength-allocation policy, whereas the teacher remains active during experience collection, exploration, policy exploitation, and testing. Hence, the teacher does not eliminate exploration; rather, it prevents actions that violate the deterministic robust and sequential feasibility conditions from being executed.

The collected experiences are stored in a prioritized experience replay (PER) buffer $\mathcal{D}$, in which transitions with larger learning errors are sampled more frequently to improve training efficiency \cite{Zheng2022RobustDRL}. The student employs a D3QN, where the Q-function $Q(s,m;\theta)$ estimates the expected cumulative return of selecting blocklength $m$ in state $s$ under network parameters $\theta$. Its Double DQN component mitigates Q-value overestimation, while the dueling architecture separately estimates the state value and the relative advantage of each action. During training, the D3QN target $y_{\mathrm{D3QN}}^{(t)}$ is computed using the online network for action selection and the target network for target-value evaluation, and the loss $\mathcal{L}(\theta_{\mathrm{train}}^{(t)})$ is obtained from the resulting temporal-difference error over the sampled PER mini-batch \cite{Berire2025SafeDRLPAoI}.

The complete Knapsack-DRL procedure is summarized in Algorithm~\ref{alg:knapsack_drl}. The algorithm consists of initialization, experience collection and replay, and training and execution. The teacher remains active in all stages and verifies the selected blocklength before execution.

\begin{algorithm}[!t]
\small
\caption{Proposed Knapsack-DRL Algorithm}
\label{alg:knapsack_drl}
\DontPrintSemicolon
\LinesNumbered
\SetKwInOut{Input}{Input}
\SetKwInOut{Output}{Output}

\Input{System parameters $N$, $B$, $\alpha$, $\beta$, $M_{\mathrm{th}}$, $W_{\mathrm{tx}}^{\max}$, $\epsilon_{\mathrm{CSI}}$, $\lambda_{\mathrm{S}}$, $\hat{\sigma}_{e,i}^{2}(0)$, $\mu$; D3QN parameters $\gamma$, $\eta$, $\varepsilon$, $|\mathcal{E}|$, $\tau$ }

\Output{Trained online-network parameters $\theta_{\mathrm{train}}^{(t)}$; teacher-verified blocklength allocation $\tilde{\mathbf m}^{(t)}$}

\textbf{Initialization:}\;
Initialize replay buffer $\mathcal{D}\gets\emptyset$\;
Randomly initialize online-network parameters $\theta_{\mathrm{train}}^{(0)}$\;
Set target-network parameters $\theta_{\mathrm{target}}^{(0)} \gets\theta_{\mathrm{train}}^{(0)}$\;

\textbf{Experience Collection and Replay:}\;
\ForEach{time frame $t$}{
    Observe $\hat g_i{(t)}$ and compute $\hat{\sigma}_{e,i}^{2}(t)$, $G_{\mathrm{B},i}(t)$, $\forall i$\;
    Construct $\mathcal{M}_i^{\mathrm{rob}}$, $\forall i$\;
    \If{$\exists i\in\{1,\ldots,N\}:\mathcal{M}_i^{\mathrm{rob}}=\emptyset$ or $\sum_{i=1}^{N} \min_{m_i\in\mathcal{M}_i^{\mathrm{rob}}} \ell_i(m_i)>\beta$}{ \textbf{return} \textsc{Infeasible}\; }
    Set $\beta_{\mathrm{rem},1}^{(t)}\gets\beta$\;
    \For{$i=1,\ldots,N$}{
        Observe $s_i^{(t)}$\;
        Select $m_i^{(t)}$ using randomized exploration\;
        Compute $L_{\mathrm{future},i}^{\min, (t)}$\;
        Construct $\mathcal{F}_{i,\mathrm{seq}}^{(t)}$\;
        \eIf{$m_i^{(t)}
        \in\mathcal{F}_{i,\mathrm{seq}}^{(t)}$}{
            Set $\tilde m_i^{(t)}\gets m_i^{(t)}$\;
        }{
            Set
            $\displaystyle
            \tilde m_i^{(t)}
            \gets
            \arg\min_{o_i\in
            \mathcal{F}_{i,\mathrm{seq}}^{(t)}}
            |o_i-m_i^{(t)}|$\;
        }
        Execute $\tilde m_i^{(t)}$\;
        Update
        $\beta_{\mathrm{rem},i+1}^{(t)}
        \gets
        \beta_{\mathrm{rem},i}^{(t)}
        -
        \ell_i(\tilde m_i^{(t)})$\;
        Observe $s_{i+1}^{(t)}$\;
    }
    
    Compute $r^{(t)}$ using~\eqref{eq:drl_reward}\;
    Store $e_i^{(t)}=(s_i^{(t)},m_i^{(t)},\tilde m_i^{(t)}, r^{(t)},s_{i+1}^{(t)})$ in $\mathcal{D}$, $\forall i$\;
    \If{$|\mathcal{D}|\geq|\mathcal{E}|$}{
        Sample mini-batch
        $\mathcal{E}^{(t)}$ from $\mathcal{D}$\;
        Compute $y_{\mathrm{D3QN}}^{(t)}$\;
        Compute
        $\mathcal{L}(\theta_{\mathrm{train}}^{(t)})$\;
        Update $\theta_{\mathrm{train}}^{(t)}$\;
        Update $\theta_{\mathrm{target}}^{(t)}$\;
    }
}

\textbf{Training and Execution:}\;
\ForEach{time frame $t$}{
    Observe $\hat g_i(t)$ and $\hat{\sigma}_{e,i}^{2}(t)$, and compute $G_{\mathrm{B},i}(t)$, $\forall i$\;
    Construct $\mathcal{M}_i^{\mathrm{rob}}$, $\forall i$\;
    Repeat the feasibility check; return \textsc{Infeasible} if it fails\;
    Set $\beta_{\mathrm{rem},1}^{(t)}\gets\beta$\;
    \For{$i=1,\ldots,N$}{
        Observe $s_i^{(t)}$\;
        Select $\displaystyle m_i^{(t)} \gets \arg\max_{m_i\in\mathcal{M}_i^{\mathrm{rob}}} Q(s_i^{(t)},m_i; \theta_{\mathrm{train}}^{(t)})$\;
        Compute $L_{\mathrm{future},i}^{\min, (t)}$ and construct $\mathcal{F}_{i,\mathrm{seq}}^{(t)}$\;
        Teacher maps $m_i^{(t)}$ to $\tilde m_i^{(t)}$ using $\mathcal{F}_{i,\mathrm{seq}}^{(t)}$\;
        Execute $\tilde m_i^{(t)}$ and update $\beta_{\mathrm{rem},i+1}^{(t)}$\;
        
    }
    
    Compute $r^{(t)}$ using~\eqref{eq:drl_reward}\;
    Store
    $e_i^{(t)}$ in $\mathcal{D}$, $\forall i$\;
    Sample $\mathcal{E}^{(t)}$ and update
    $\theta_{\mathrm{train}}^{(t)}$ and
    $\theta_{\mathrm{target}}^{(t)}$\;
}
\end{algorithm}

In the initialization phase, the replay buffer $\mathcal{D}$, online and target D3QN networks, system parameters, and learning parameters are initialized (Lines 1--4). During experience collection, the imperfect CSI is observed, the CSI-error variance estimates are updated, and the Bernstein-based effective channel-power bounds are computed. These quantities are then used to construct the robust feasible blocklength sets and determine the scheduling load and power cost associated with each candidate blocklength (Lines 6--8). Before sequential allocation begins, the algorithm verifies that every node has at least one robustly feasible blocklength and that the sum of the minimum scheduling loads does not exceed the schedulability budget. If either condition is not satisfied, the corresponding episode is terminated as infeasible (Lines 9--10). The nodes are then processed sequentially. At each decision step, the student observes the current state and proposes a blocklength using randomized exploration (Lines 13--14). The teacher constructs the sequentially feasible action set by checking the remaining schedulability budget and the future-budget guard (Lines 15--16). A feasible student action is executed without modification, whereas an infeasible action is projected onto the closest sequentially feasible blocklength in $\mathcal{F}_{i,\mathrm{seq}}^{(t)}$ (Lines 17--20). After the verified action is executed, the remaining schedulability budget is updated and the algorithm proceeds to the next node (Lines 21--23). Once the replay buffer contains sufficiently many transitions, a prioritized mini-batch is sampled to compute the D3QN target and loss and update the online and target networks (Lines 26--31). 

During training and execution, the student selects the blocklength with the highest estimated Q-value. The teacher remains active and verifies every selected action before execution (Lines 39--42). The verified action is executed, the remaining budget is updated, and the experience is stored (Lines 43--45). After all nodes are processed, the frame-level reward is computed and the networks are updated using replayed experiences (Lines 44--46); this procedure is repeated for all time frames (Line 33).

\section{Performance Evaluation}
\label{sec:performance_evaluation}

This section evaluates the proposed Knapsack-DRL framework against representative robust and non-robust safe-DRL, rule-based, and value-based DRL resource-allocation schemes in terms of power efficiency, PAoI reliability, schedulability, robustness to CSI uncertainty, scalability with network size, and online decision time.

\subsection{Simulation Setup}
\label{subsec:simulation_setup}

Simulations are conducted for a WNCS in which $N$ sensor nodes transmit status updates to a central controller over a shared wireless channel. The channel model incorporates distance-dependent path loss, log-normal shadowing, and small-scale fading. The path loss is modeled as $PL(\rho_i)=PL(d_0)+10\zeta\log_{10}(\rho_i/d_0)+Z_i$, where $\rho_i$ is the distance between sensor node $i$ and the controller, $PL(d_0)=35.3$ dB at the reference distance $d_0=1$ m, $\zeta=3.76$ is the path-loss exponent, and $Z_i$ is a zero-mean Gaussian shadowing variable with a standard deviation of $4$ dB \cite{EUTRAccess2010}. The small-scale fading coefficient follows a circularly symmetric complex Gaussian distribution. The receiver noise power is calculated using a noise power spectral density of $N_0=-174$ dBm/Hz and the system bandwidth $B$. At the beginning of each frame $t$, the controller obtains the channel estimate $\hat g_i(t)$ from a known pilot sequence using the least-squares (LS) method \cite{Barhumi2003Training}. A second LS estimate $\hat g'_i(t)$ is obtained within the same coherence interval for CSI-error variance estimation. The CSI error variance estimate is then updated using the exponentially weighted moving average (EWMA) algorithm as $\hat{\sigma}_{e,i}^{2}(t)=(1-\mu)\hat{\sigma}_{e,i}^{2}(t-1)+\frac{\mu}{2}\left|\hat g_i(t)-\hat g'_i(t)\right|^{2}$, where $\mu$ is the smoothing coefficient \cite{Lee2026TemperatureAdaptive}. All simulation parameters are given in Table~\ref{tab:simulation_parameters}.

\begin{table}[t]
\centering
\caption{Simulation Parameters}
\label{tab:simulation_parameters}
\scriptsize
\setlength{\tabcolsep}{2.5pt}
\renewcommand{\arraystretch}{0.95}
\resizebox{0.96\columnwidth}{!}{%
\begin{tabular}{|c|c|c|c|}
\hline
\textbf{Parameter} & \textbf{Value} &
\textbf{Parameter} & \textbf{Value} \\
\hline
$B$ & 100 kHz & $M_{\mathrm{th}}$ & 200 symbols \\
\hline
$L_i$ & 100 bits & $\beta$ & 0.20 \\
\hline
$\delta$ & 0.99 & $\alpha$ & 101 ms \\
\hline
$W_{\mathrm{tx}}^{\max}$ & 250 mW & $W_c$ & 5 mW \\
\hline
$N_0$ & $-174$ dBm/Hz & Shadowing std. & 4 dB \\
\hline
$PL(d_0)$ & 35.3 dB & $\zeta$ & 3.76 \\
\hline
$\hat{\sigma}_{e,i}^{2}(0)$ & 0.01 &
$\epsilon_{\mathrm{CSI}}$ & 0.05 \\
\hline
$\lambda_{\mathrm{S}}$  & $10^{-3}$&
$\mu$ & 0.1\\
\hline
\end{tabular}%
}
\vspace{-2mm}
\end{table}

The proposed Knapsack-DRL uses the state representation in \eqref{eq:drl_state}, resulting in an input dimension of six. The D3QN consists of three ReLU-activated hidden layers with 32, 64, and 300 neurons, followed by a dueling output layer that produces one state value and $|\mathcal{A}|$ action-advantage values.

All learning-based algorithms are trained for $10,000$ episodes and evaluated over $500$ independent test realizations. Three imperfect-CSI scenarios are considered: $(N,\sigma_e^2) \in \{(30,0.002),(30,0.02),(50,0.02)\}$, with $\beta=0.2$. The mini-batch size is $|\mathcal{E}|=64$, the discount factor is $\gamma=0.666$, and the soft-update rate is $\tau=10^{-3}$. The learning rate is initialized as $\eta^{(0)}=3\times10^{-4}$ with decay rate $\alpha_{\eta}=10^{-3}$, while the exploration rate is initialized as $\varepsilon^{(0)}=1$ and decays at rate $\alpha_{\varepsilon}=10^{-4}$.

Performance is evaluated in terms of total power, normalized PAoI reliability and scheduling load, constraint-violation rates, feasible episode rate, and decision time. Normalized values not exceeding one satisfy their respective constraints. An episode is feasible when all node-level PAoI and power constraints and the global schedulability constraint are satisfied. All learning-based methods are implemented using PyTorch \cite{paszke2019pytorch}. The implementation code is available in \cite{sariisik2026knapsackgithub}.

\subsection{Benchmark Algorithms}
\label{subsec:benchmark_algorithms}

The learning-based benchmark algorithms use an input dimension of $3N+3$ and three hidden layers with 32, 64, and 300 neurons. They differ in their treatment of CSI uncertainty, network architecture, and feasibility-control mechanism.

\begin{itemize}

\item \textbf{Non-robust Safe-DRL \cite{Berire2025SafeDRLPAoI}:}
This method assumes perfect CSI knowledge and applies teacher-based feasibility verification without accounting for CSI uncertainty. 

\item \textbf{Robust Safe-DRL:}
This method extends the teacher-student framework in \cite{Berire2025SafeDRLPAoI} by incorporating the Bernstein effective channel-power lower bound. Infeasible allocations are projected onto the nearest robust feasible allocation.

\item \textbf{D3QN \cite{Zou2023RISD3QN}:}
This benchmark uses Double DQN with a dueling architecture. It does not incorporate Bernstein-based CSI protection or teacher-based action verification.

\item \textbf{DDQN \cite{Bui2020DDQNBattery}:}
This method uses Double DQN without the dueling architecture. Similar to D3QN, it does not include robust CSI protection or an explicit feasibility-control mechanism.

\item \textbf{Robust Rule-Based:}
This non-learning benchmark selects blocklengths from the Bernstein-based robust feasible set using a deterministic rule that favors lower transmit power while accounting for the remaining schedulability budget.

\end{itemize}

\subsection{Simulation Results}
\label{subsec:simulation_results}

\begin{figure*}[!t]
    \centering

    \makebox[\textwidth][c]{%
        \includegraphics[width=0.55\textwidth]{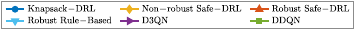}}

    \par\vspace{-2mm}

    \subfloat[]{%
        \includegraphics[width=0.235\textwidth]{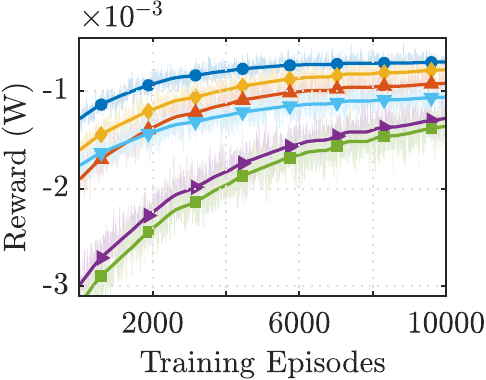}
        \label{fig:n30_low_reward}}
    \hfill
    \subfloat[]{%
        \includegraphics[width=0.235\textwidth]{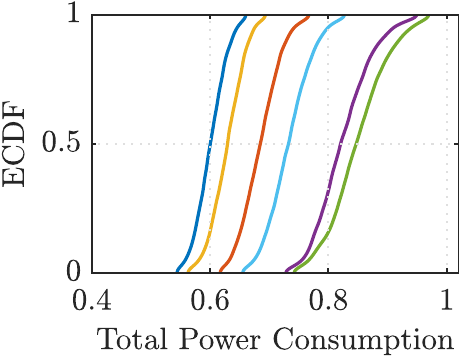}
        \label{fig:n30_low_ecdf}}
    \hfill
    \subfloat[]{%
        \includegraphics[width=0.235\textwidth]{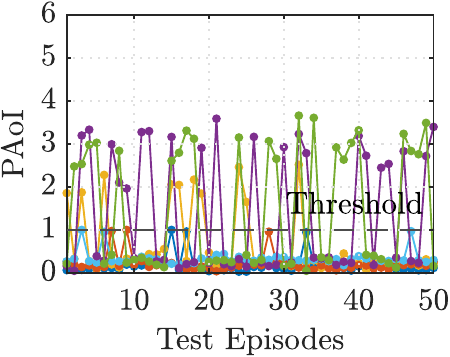}
        \label{fig:n30_low_paoi}}
    \hfill
    \subfloat[]{%
        \includegraphics[width=0.235\textwidth]{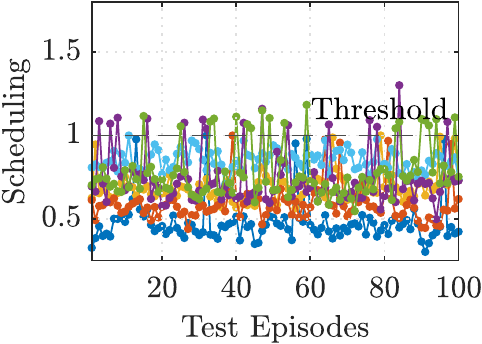}
        \label{fig:n30_low_sched}}

    \par\vspace{-1mm}

    \subfloat[]{%
        \includegraphics[width=0.235\textwidth]{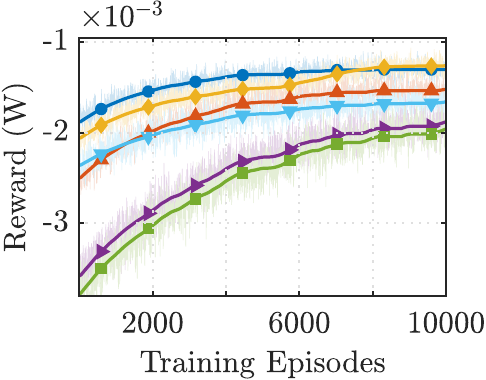}
        \label{fig:n30_high_reward}}
    \hfill
    \subfloat[]{%
        \includegraphics[width=0.235\textwidth]{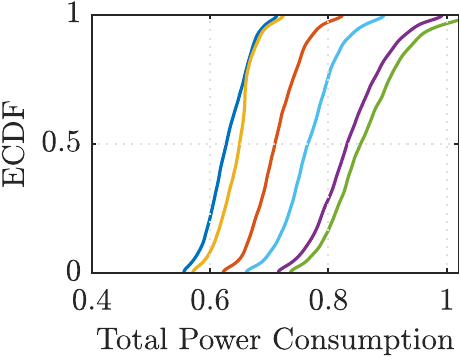}
        \label{fig:n30_high_ecdf}}
    \hfill
    \subfloat[]{%
        \includegraphics[width=0.235\textwidth]{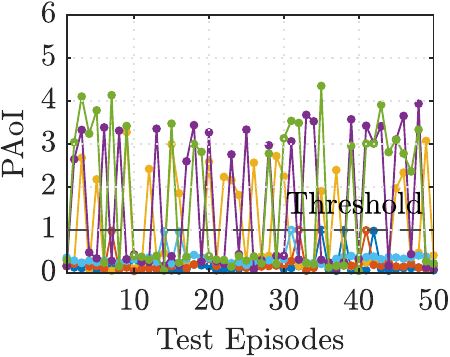}
        \label{fig:n30_high_paoi}}
    \hfill
    \subfloat[]{%
        \includegraphics[width=0.235\textwidth]{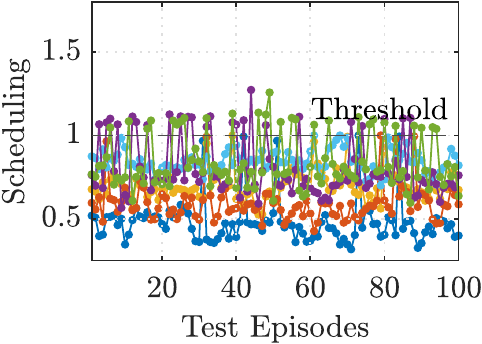}
        \label{fig:n30_high_sched}}

    \par\vspace{-1mm}

    \subfloat[]{%
        \includegraphics[width=0.235\textwidth]{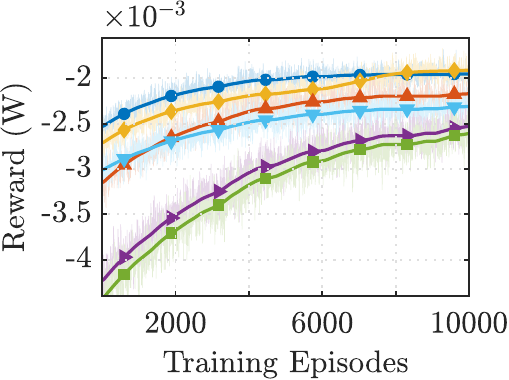}
        \label{fig:n50_reward}}
    \hfill
    \subfloat[]{%
        \includegraphics[width=0.235\textwidth]{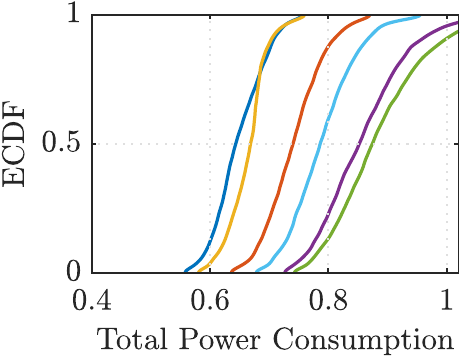}
        \label{fig:n50_ecdf}}
    \hfill
    \subfloat[]{%
        \includegraphics[width=0.235\textwidth]{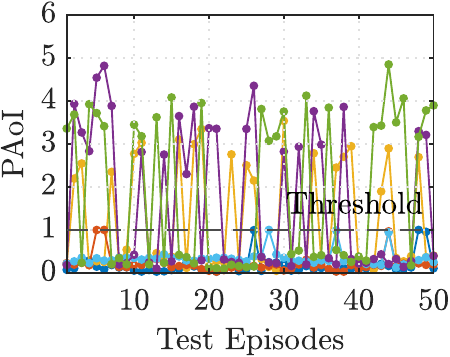}
        \label{fig:n50_paoi}}
    \hfill
    \subfloat[]{%
        \includegraphics[width=0.235\textwidth]{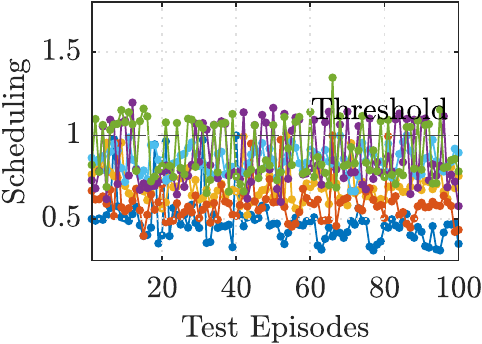}
        \label{fig:n50_sched}}

    \vspace{-2mm}
    \caption{Performance comparison under imperfect CSI for $(N,\sigma_e^2)=(30,0.002)$ in (a)--(d), $(30,0.02)$ in (e)--(h), and $(50,0.02)$ in (i)--(l). Within each group, the panels show the training reward evolution, the empirical cumulative distribution function (ECDF) of total power consumption, the normalized PAoI constraint metric, and the normalized schedulability load.}
    \label{fig:combined_performance}
\end{figure*}

Fig.~\ref{fig:combined_performance} compares the algorithms under the three
considered imperfect-CSI scenarios. 

\subsubsection{Low CSI Uncertainty ($N=30$ and $\sigma_e^2=0.002$)}

Fig.~\ref{fig:combined_performance}(a) shows the reward evolution for different algorithms in a network with $N=30$ and $\sigma_e^2=0.002$. Knapsack-DRL converges to the highest steady-state reward among the learning-based methods, demonstrating its ability to reduce power consumption while maintaining feasibility. Robust Safe-DRL and Robust Rule-Based attain lower rewards because their robust feasibility mechanisms lead to more conservative actions.

Fig.~\ref{fig:combined_performance}(b) presents the ECDF of normalized total power. Knapsack-DRL generally consumes less power than the other robust methods by accounting for the current cost, remaining schedulability budget, and minimum resource requirements of unscheduled nodes. Non-robust Safe-DRL may achieve lower nominal power by excluding a CSI robustness margin, but its allocations may be infeasible under the actual channel.

Figs.~\ref{fig:combined_performance}(c) and \ref{fig:combined_performance}(d) present the normalized PAoI and schedulability constraint values, respectively. Knapsack-DRL, Robust Safe-DRL, and Robust Rule-Based satisfy the PAoI requirement due to their Bernstein-based feasibility verification. In contrast, Non-robust Safe-DRL, D3QN, and DDQN exhibit PAoI violation rates of $20.97\%$, $41.94\%$, and $44.28\%$, respectively. D3QN and DDQN also violate the schedulability constraint in $15.24\%$ and $18.37\%$ of the reported realizations, respectively, because they do not explicitly control the shared schedulability budget.

\subsubsection{Increased CSI Uncertainty ($N=30$ and $\sigma_e^2=0.02$)}

Fig.~\ref{fig:combined_performance}(e) shows the reward evolution when the CSI error variance is increased to $\sigma_e^2=0.02$ for $N=30$. Knapsack-DRL maintains stable convergence despite the greater channel uncertainty. Non-robust Safe-DRL achieves a slightly higher nominal reward because it ignores CSI uncertainty. However, this gain is obtained by selecting less conservative actions that frequently violate the PAoI requirement under the actual channel.

Fig.~\ref{fig:combined_performance}(f) presents the corresponding power consumption distribution. The robust methods consume more power as the CSI uncertainty increases because a larger uncertainty level reduces the Bernstein effective channel-power lower bound and consequently increases the transmit power required to satisfy the robust PAoI condition. Nevertheless, Knapsack-DRL remains the most power-efficient robust method because its sequential policy uses the common schedulability budget more effectively than Robust Safe-DRL and Robust Rule-Based.

Figs.~\ref{fig:combined_performance}(g) and
\ref{fig:combined_performance}(h) show the PAoI and schedulability performance under the larger CSI error variance. The PAoI violation rates of Non-robust Safe-DRL, D3QN, and DDQN increase to $36.31\%$, $42.33\%$, and $45.16\%$, respectively. In contrast, the Bernstein-based methods remain feasible. D3QN and DDQN violate the schedulability constraint in $23.68\%$ and $27.42\%$ of the reported realizations, respectively, because they lack an explicit safety mechanism for controlling the common scheduling budget. The comparison between the two uncertainty levels shows that the reliability degradation of non-robust methods becomes more pronounced as the CSI error variance increases.

\subsubsection{Larger Network ($N=50$ and $\sigma_e^2=0.02$)}

Fig.~\ref{fig:combined_performance}(i) shows the reward evolution for a larger network with $N=50$ and $\sigma_e^2=0.02$. Knapsack-DRL maintains stable training despite the longer sequential decision horizon and stronger coupling among the blocklength decisions. Its higher reward relative to the other robust methods indicates that the future-budget guard helps prevent early decisions that are individually feasible but leave an inefficient resource distribution for the remaining nodes.

Fig.~\ref{fig:combined_performance}(j) compares the normalized total power consumption in the same setting. Knapsack-DRL consumes less power than Robust Safe-DRL and Robust Rule-Based. Non-robust Safe-DRL may again attain slightly lower nominal power because it omits the CSI uncertainty margin; however, its apparent power advantage is accompanied by frequent PAoI violations.

Figs.~\ref{fig:combined_performance}(k) and \ref{fig:combined_performance}(l) present the PAoI and schedulability results for the larger network. Knapsack-DRL, Robust Safe-DRL, and Robust Rule-Based satisfy the PAoI requirement, whereas Non-robust Safe-DRL, D3QN, and DDQN exhibit violation rates of $37.68\%$, $44.07\%$, and $47.21\%$, respectively.  D3QN and DDQN violate the schedulability constraint in $35.42\%$ and $39.18\%$ of the reported realizations, respectively, due to the tighter schedulability constraint as the number of nodes increases.

\subsubsection{Scalability and Online Decision Time}

\begin{figure*}[!t]
    \centering

    \includegraphics[width=0.5\textwidth]{Figures/Common_Legend.pdf}

    \makebox[\textwidth][c]{%
        \begin{minipage}[t]{0.35\textwidth}
            \centering
            \includegraphics[width=\linewidth]{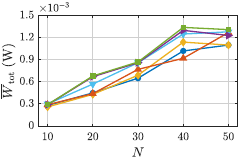}

            \vspace{-1mm}
            \makebox[\linewidth][c]{\hspace{9mm}(a)}
        \end{minipage}
        \hspace{0.04\textwidth}
        \begin{minipage}[t]{0.35\textwidth}
            \centering
            \includegraphics[width=\linewidth]{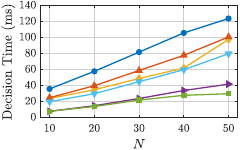}

            \vspace{-1mm}
            \makebox[\linewidth][c]{\hspace{9mm}(b)}
        \end{minipage}
    }

    \vspace{-1mm}

    \caption{Average total power consumption and online decision time for different numbers of sensor nodes with $\sigma_e^2=0.02$: (a) average total power consumption and (b) average online decision time per frame.}
    \label{fig:power_complexity_vs_nodes}
\end{figure*}

Fig.~\ref{fig:power_complexity_vs_nodes}(a) compares the average total power consumption across different network sizes. Power consumption increases with $N$ because a larger number of sensor nodes must be served within the common schedulability budget. Among the robust methods, Knapsack-DRL achieves the lowest total power for feasible solutions, particularly in larger networks, by allocating the shared scheduling resources more efficiently. Non-robust Safe-DRL attains relatively low nominal power because it does not account for CSI uncertainty, but its allocations exhibit substantial PAoI violations. Robust Safe-DRL and Robust Rule-Based require more power than Knapsack-DRL despite using the same Bernstein-based channel protection, indicating that the proposed sequential policy and future-budget guard improve the utilization of the available schedulability budget. D3QN and DDQN consume more power because they lack model-based feasibility guidance. 

Fig.~\ref{fig:power_complexity_vs_nodes}(b) shows the average online decision time per frame. The online decision time increases approximately linearly with $N$ for all methods. Knapsack-DRL requires more decision time due to sequential future-budget verification, which the Safe-DRL methods do not perform. Robust Rule-Based avoids neural-network inference but must still evaluate the robust feasibility and power cost of the candidate blocklengths. D3QN and DDQN have the lowest online decision times because they execute their network outputs without teacher verification. Their lower computational cost, however, is accompanied by substantially higher PAoI and, in several settings, schedulability violation rates.

\section{Conclusion}
\label{sec:conclusion}

This paper proposes a robust Knapsack-DRL framework for WNCS resource allocation under imperfect CSI, using the Bernstein inequality to transform the probabilistic PAoI constraint into a deterministic robust condition. The derived optimality conditions eliminate the sampling-period and transmit-power variables, reducing the original problem to an MCKP. A sequential D3QN agent solves this problem with a teacher--student mechanism that verifies scheduling feasibility, the remaining schedulability budget, and a future-budget guard. Simulations across different CSI uncertainty levels and network sizes show that Knapsack-DRL achieves the lowest power among the robust methods while maintaining PAoI, transmit-power, and schedulability feasibility. This gain stems from coordinated decisions based on the current allocation cost and remaining-node resource requirements, providing a favorable tradeoff among power efficiency, robust feasibility, and online decision time despite the additional computational overhead, whereas less coordinated robust methods consume more power and non-robust methods incur substantial violations. In future work, we will extend the proposed framework to distributionally robust resource allocation under unknown CSI-error distributions and develop computationally efficient sequential decision-making methods to enhance robustness while reducing online computation time.

\bibliographystyle{IEEEtran}
\bibliography{References}

\end{document}